\documentclass[11pt]{article}
\usepackage[T1]{fontenc}
\usepackage[margin=1in]{geometry}
\usepackage{authblk}

\usepackage{cite}
\usepackage{amsmath,amssymb,amsfonts}
\usepackage{graphicx,color}
\usepackage{textcomp}
\usepackage{acro}
\usepackage{booktabs}
\usepackage{makecell}
\usepackage{tabularx}
\usepackage{float} 
\usepackage[caption=false,font=footnotesize]{subfig}
\usepackage[hidelinks]{hyperref}

\newcommand{\revised}[1]{\textcolor{black}{#1}}

\DeclareAcronym{obu}{
	short			= OBU ,
	long			= On-board Unit,
}
\DeclareAcronym{rsu}{
    short           = RSU ,
    long            =Roadside Unit,
}

\DeclareAcronym{v2i}{
    short           = V2I,
    long            =Vehicle to Infrastructure,
}
\DeclareAcronym{v2v}{
    short           = V2V,
    long            =Vehicle to Vehicle,
}
\DeclareAcronym{v2x}{
    short           = V2X,
    long            =Vehicle to Everything,
}
\DeclareAcronym{v2p}{
    short           = V2P,
    long            =Vehicle to Pedestrian,
}
\DeclareAcronym{v2n}{
    short           = V2N,
    long            =Vehicle to Network,
}

\DeclareAcronym{denm}{
    short           = DENM,
    long            =Decentralized Environmental Notification Message,
}
\DeclareAcronym{cam}{
    short           = CAM,
    long            =Cooperative Awareness Message,
}

\DeclareAcronym{vam}{
    short           = VAM,
    long            = Vulnerable Road User Awareness Message,
}
\DeclareAcronym{vru}{
    short           = VRU,
    long            = Vulnerable Road User,
}

\DeclareAcronym{etsi}{
    short           = ETSI,
    long            =European Telecommunications Standards Institute,
}

\DeclareAcronym{its}{
    short           = ITS,
    long            = Intelligent Transportation System,
}
\DeclareAcronym{c-its}{
    short           = C-ITS,
    long            = Cooperative Intelligent Transportation System,
}
\DeclareAcronym{dds}{
    short           = DDS,
    long            = Data Distribution Service,
}
\DeclareAcronym{ros2}{
    short           = ROS2,
    long            = Robot Operating System 2,
}
\DeclareAcronym{its-g5}{
    short           = ITS-G5,
    long            = Intelligent Transportation System Generation 5,
}

\DeclareAcronym{ar}{
    short           = AR,
    long            = Augmented Reality,
}

\DeclareAcronym{mr}{
    short           = MR,
    long            = Mixed Reality,
}

\DeclareAcronym{c-v2x}{
    short           = C-V2X,
    long            = Cellular - Vehicle To Everything,
}

\DeclareAcronym{vanet}{
    short           = VANET,
    long            = Vehicular Ad-hoc Network,
}

\DeclareAcronym{av}{
    short           = AV,
    long            = Autonomous Vehicle,
}

\DeclareAcronym{atcll}{
    short           = ATCLL,
    long            = Aveiro Tech City Living Lab,
}

\DeclareAcronym{mec}{
    short           = MEC,
    long            = Multi-Access Edge Computing,
}
\DeclareAcronym{5gaa}{
    short           = 5GAA,
    long            = 5G Automotive Association,
}

\DeclareAcronym{ui}{
    short           = UI,
    long            = User Interface,
}

\DeclareAcronym{ux}{
    short           = UX,
    long            = User Experience,
}

\DeclareAcronym{hmd}{
    short           = HMD,
    long            = Head Mounted Display,
}

\DeclareAcronym{vm}{
    short           = VM,
    long            = Virtual Machine,
}

\DeclareAcronym{e2e}{
    short           = E2E,
    long            = End-to-End,
}

\DeclareAcronym{p2p}{
    short           = P2P,
    long            = Peer-to-Peer,
}

\DeclareAcronym{rtsp}{
    short           = RTSP,
    long            = Real Time Streaming Protocol,
}

\DeclareAcronym{ati}{
    short           = ATI,
    long            = Affinity for Technology Interaction,
}

\DeclareAcronym{sus}{
    short           = SUS,
    long            = System Usability Scale,
}

\DeclareAcronym{asr}{
    short           = ASR,
    long            = Automatic Speech Recognition,
}

\DeclareAcronym{stt}{
    short           = STT,
    long            = Speech-To-Text,
}

\DeclareAcronym{ai}{
    short           = AI,
    long            = Artificial Intelligence,
}

\DeclareAcronym{nlu}{
    short           = NLU,
    long            = Natural Language Understanding,
}

\DeclareAcronym{wer}{
    short           = WER,
    long            = Word Error Rate,
}

\DeclareAcronym{cer}{
    short           = CER,
    long            = Character Error Rate,
}

\DeclareAcronym{vad}{
    short           = VAD,
    long            = Voice Activation Detection,
}

\DeclareAcronym{tts}{
    short           = TTS,
    long            = Text-To-Speech,
}

\DeclareAcronym{dtw}{
    short           = DTW,
    long            = Dynamic Time Warping,
}

\DeclareAcronym{hud}{
    short           = HUD,
    long            = Heads-up Display,
}

\DeclareAcronym{ehmi}{
    short           = eHMI,
    long            = External Human-Machine Interface,
}

\DeclareAcronym{vr}{
    short           = VR,
    long            = Virtual Reality,
}

\DeclareAcronym{tia}{
    short           = TiA,
    long            = Trust in Automation,
}

\DeclareAcronym{bh}{
    short           = BH,
    long            = Benjamini--Hochberg,
}

\DeclareAcronym{hci}{
    short           = HCI,
    long            = Human-Computer Interaction,
}

\begin{document}

\title{Talking with Cars: Situational Companionship in Pedestrian--Autonomous Vehicle Interaction}


\author[1,2]{Andr\'e Cl\'erigo\thanks{Corresponding author:
\href{mailto:andreclerigo@ua.pt}{andreclerigo@ua.pt}}}
\author[3]{Maximilian Schrapel}
\author[2]{Gon\c{c}alo Silva}
\author[1,2]{Pedro Rito}
\author[1,2]{Susana Sargento}
\author[3,4]{Alexey Vinel}
\affil[1]{University of Aveiro, Aveiro, Portugal}
\affil[2]{Instituto de Telecomunica\c{c}\~oes, Aveiro, Portugal}
\affil[3]{Karlsruhe Institute of Technology (KIT), Karlsruhe, Germany}
\affil[4]{Halmstad University, Halmstad, Sweden}
\date{}
\maketitle

\begin{abstract}
Autonomous Vehicles (AVs) normally communicate with pedestrians through vehicle motion or external displays. Road interactions, however, are reciprocal as people may want to initiate requests and look for acknowledgments. \revised{We proposed Talking with Cars as an optional way for pedestrians to ask an approaching vehicle to stop and see its response. An Augmented Reality (AR) headset captures speech and displays vehicle state. Vehicle-to-Everything (V2X) messages carried over ITS-G5 relay the request to a physical vehicle, which retains control of the maneuver.} Twenty participants encountered a physical autonomous vehicle on a restricted outdoor road under three conditions. \revised{They wore the headset without feedback, with an AR approach warning, and with the same warning plus a spoken stop request and visual acknowledgment of yielding.} Participants reported lower self-perceived workload with approach information than with the headset alone. \revised{Compared with the headset alone, the request condition yielded higher perceived safety. Exploratory questionnaire results also indicated that participants found the vehicle easier to understand and predict. Neither measure differed significantly between the request condition and the warning alone.} We develop situational companionship as a design lens for reciprocal road interaction while retaining vehicle maneuver authority. 
\end{abstract}




\section{Introduction}
\begin{figure*}
  \centering
  \includegraphics[width=\linewidth]{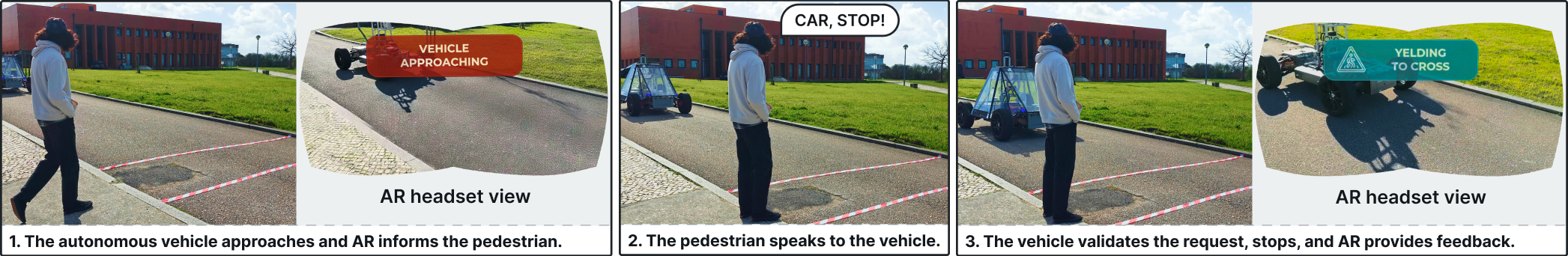}
  \caption{\label{fig:scenario}Interaction illustrated for the \emph{Talking with Cars} system. The pedestrian receives an \acs{ar} notification about an approaching vehicle, requests the vehicle to stop, and observes the vehicle's yielding response through \acs{ar}. The pedestrian remains responsible for judging when to cross.}
\end{figure*}

Introducing \acp{av} into mixed traffic raises questions about how pedestrians and vehicles can understand one another. Prior work has examined how \acp{av} communicate with pedestrians~\cite{howshouldavsinteract}. 
An \ac{av} must detect and plan around pedestrians, but pedestrians must also understand what the vehicle has perceived and what it will do next~\cite{rasouli2020autonomous,rouchitsas2019ehmi}. Human drivers and pedestrians already coordinate through vehicle motion, situational context, and occasional explicit signals~\cite {lee2020road,sucha2017pedestrian,rasouli2020autonomous}. 
These encounters are often brief, yet they are two-way: either party can initiate, and both look for acknowledgment. Removing the human driver does not remove the pedestrian’s need to start such an exchange.

\Acp{ehmi} enable \acp{av} to communicate detection, motion, instructions, and cues through light signals, displays, and projections~\cite{habibovic2018communicating,multimodalinteraction,rouchitsas2019ehmi,dey2020taming,colley2020design,dey2024multimodal}. However, these operate as a broadcast interface, positioning the pedestrian as only a receiver. Not only does this remove power from users, but when a signal fails, the pedestrian is left to infer what happened \cite{colley2020intention}. A request channel allows the pedestrian to contribute something that the vehicle is expected to consider. Recognizing that contribution creates an interaction obligation for the system to show whether it got the request, understood it, and can act on it.

We investigate pedestrian-initiated interaction through \emph{Talking with Cars}, a wearable \ac{ar} and speech interface. \revised{The headset displays an approach warning, captures a spoken stop request, and shows when the vehicle yielded,} creating a bidirectional multimodal interaction system. 

The pedestrian chooses whether to make a request, and the \ac{av} retains authority over the maneuver. The wearable provides an additional channel for people who wish to use it. Pedestrians should be able to cross without carrying a device or making a request, and the vehicle remains responsible for responding to people without equipment.

We enable a minimal conversational structure in which either the pedestrian or the \ac{av} can initiate an exchange. In the tested scenario, pedestrian requests can be acknowledged, accepted, or refused, with accepted requests translating into vehicle action. These properties are closely related to the foundation of human communication: participants coordinate by providing evidence that an utterance has been heard and understood well enough for the current purpose~\cite{clark1991grounding}. This framing treats the vehicle as a companion, since there is coordination during a road encounter. It is known that people can apply social expectations to computational systems~\cite{nass1994computers}, and anthropomorphic framing can influence trust in an \ac{av}~\cite{waytz2014mind}. 

The interaction choices were informed by a preceding online survey ($N=124$) of candidate \ac{ar} cues and \revised{spoken} requests for pedestrian--\ac{av} interaction~\cite{clerigo2026evaluating}. We selected \textsc{Vehicle Approaching} and \textsc{Stop} for an outdoor evaluation with physical and connected road infrastructure. \autoref{fig:scenario} illustrates this interaction loop. We extend Clérigo et al.'s output-oriented approach for communicating vehicle motion through \ac{ar} feedback~\cite{clerigo2024safearcross} with a speech channel and yielding feedback. 

Twenty participants experienced three within-subject conditions: a headset without feedback (No \ac{ar}), vehicle approach information through \ac{ar} feedback (\ac{ar}), and approach information through \ac{ar} with speech input and yielding \ac{ar} feedback (\revised{labeled Voice in the study materials). The study compares these encounters through subjective and objective metrics on self-perceived workload, perceived safety, responses to the trust questionnaire, usability, and crossing behavior.}

\revised{Participants reported lower workload with the approach warning than with the headset alone. The Voice condition yielded higher perceived safety than the headset alone. Neither workload nor perceived safety differed significantly between Voice and \ac{ar}.}

The paper contributes with a \revised{design, implementation and} outdoor evaluation of a wearable 
request--response system with 
a physical \ac{av}. We use \emph{situational companionship} as a design lens for brief, reciprocal coordination in which pedestrians can initiate requests and receive feedback, while the vehicle retains authority over whether and how to act. \revised{We examine what pedestrians could infer from a yielding acknowledgment while the vehicle approached, and how that experience compared with receiving the approach warning alone.}

\section{Related Work}
\label{sec:rw}
Pedestrian--\ac{av} communication has been widely studied, yet most approaches focus on how vehicles communicate with pedestrians rather than how both can exchange information. The following section reviews prior work on vehicle legibility and reciprocal interaction, wearable \ac{ar} as a personalized vehicle interface, and speech-based vehicle addressability. Across these areas, we highlight the challenge of supporting conversations between pedestrians and \acp{av} in the real world.

\subsection{Vehicle legibility and pedestrian initiative}
In road encounters, pedestrians primarily rely on vehicle motion cues. Speed, deceleration, and stopping distance are linked to the perceived likelihood that the vehicle will yield \cite{lee2020road,rasouli2020autonomous,rodriguezpalmeiro2018interaction,dewinter2022gimmick}. \Acp{ehmi} are used in \acp{av} to supplement the vehicle's implicit cues, and tackle the absence of human cues by providing explicit information using text, symbols, light patterns, projections, sound, and anthropomorphic displays~\cite{ehmicontribution,rouchitsas2019ehmi,dey2020taming,dey2024multimodal,man2025review}. Comparative studies investigate how these choices affect comprehension and crossing judgments~\cite{howshouldavsinteract,declercq2019external}. Work on multimodal displays extends \acp{ehmi} to combine signals~\cite{dey2024multimodal,multimodalinteraction}. In this study, we use multimodal interfaces to describe vehicle state and acknowledge requests.

Nevertheless, road interaction also includes pedestrian-initiated signals that convey crossing intent, gratitude, warnings, hesitation, indications, or permission to proceed. Colley et al.~\cite{colley2021feedback} found that feedback to a pedestrian's signal affected how an \ac{av} was experienced; separately, they also found that visualizing pedestrian-intention recognition connected this intermediate state to trust and cognitive load~\cite{colley2020intention}. Recent work distinguishing communicated vehicle state from intent further underscores that intermediate interface states, and their absence, shape trust and crossing behavior~\cite{eisele2025stateintent}.

Regarding trust, previous work shows that highly reassuring or permission-like cues are found to invite overtrust or less careful crossing~\cite{hollander2019overtrust,lee2025notalways}. Additionally, these signals become harder to attribute around multiple pedestrians, vehicles, and conflicting recipients~\cite{colley2020design,colley2023scalability,lyu2024scalable}. Recent work has extended evaluation to pedestrians, manual drivers, and cyclists sharing the road~\cite{colley2026all}.

\subsection{\revised{Wearable interfaces for pedestrians}}
Wearable \ac{ar} can convey information to users about their surroundings without the need to look down at a phone or locate a small display on an approaching vehicle. \revised{In a multi-vehicle simulation, Tran et al.~\cite{tran2022wearable} let pedestrians tap virtual glasses to send a crossing request. An immediate acknowledgment preceded the vehicles' responses. Participants favored being able to initiate the request.} Tabone et al.~\cite{tabone2021towards} developed \ac{ar} prototypes spanning detection, intent, and crossing guidance with spatial cues. Similarly, in an outdoor experiment with a virtual vehicle and tethered headset, Aleva et al.~\cite{aleva2024augmented} showed that reference frame and cue placement shape how \ac{ar} feedback is noticed and interpreted. Other comparisons likewise show that added \ac{ar} information can trade clarity against cognitive effort~\cite{prattico2021comparing}.

SafeARCross demonstrated \ac{ar} collision warnings and virtual traffic lights using a headset, connected infrastructure~\cite{atcll}, and a physical vehicle in an outdoor environment~\cite{clerigo2024safearcross}. That work treated \ac{ar} as an output channel. The wider literature likewise shows that \ac{ar} cues must be designed around attention rather than technological novelty~\cite{dontpanic,bikear}. The present study extends this line of work with pedestrian speech input and request-related responses.

\revised{The choice of wearable also determines how a pedestrian can receive a response. Participants in Tran et al.'s study suggested smartwatches as an alternative to glasses~\cite{tran2022wearable}. A wrist-worn device could signal receipt through vibration, whereas a head-worn display can show which action the vehicle is taking without requiring the wearer to look down. We evaluated the latter arrangement. Its field of view, outdoor legibility, and potential to draw attention away from traffic constrain how its results transfer to other devices.}

\subsection{Speech, addressability, and expectations}
\revised{We use conversational concepts 
grounded in the evidence that communicators establish mutual agreement by exchanging enough information for understanding the task~\cite{clark1991grounding}, and that turn-taking rules indicate who may act next and how timing must be paced~\cite{levinson2015turntaking}.} 
The user's stop request is followed by visible recognition, and then the vehicle response forms a minimal exchange, while silence or contradictory feedback creates a breakdown requiring repair. The vehicle is not a social peer, however. Mixed-initiative principles emphasize uncertainty, initiative, and the cost of erroneous action~\cite{horvitz1999principles}. In our setting, the pedestrian can initiate a request while the vehicle retains authority over the maneuver.

Studies of voice assistants in the home describe interaction as an activity involving interpretation and repair~\cite{porcheron2018voice}. Speech emitted by a vehicle has also been studied as an external communication modality~\cite{zhang2024external}. Our prototype reverses that direction at input from the pedestrian. Automotive voice research further shows that response delay is itself an interaction quality, as a delayed answer may be interpreted as failure rather than processing~\cite{funk2020voicedelay,sogemeier2024latency}, with the aggravated dimension of vehicles continuing to move while users wait for feedback. 


\revised{Speech interfaces} can also provide valuable access for users with impairments~\cite{pradhan2018accessibility}. At the same time, accessibility needs to be considered explicitly when designing vehicle feedback~\cite{xu2026inclusive}. Road noise, accents, language, overlapping speakers, privacy, and the discomfort of speaking aloud can all hinder the adoptability of this method. Documented disparities in commercial \ac{asr} caution against treating one controlled recognition result as population-wide performance~\cite{koenecke2020racial}. Moreover, camera-equipped \ac{ar} glasses additionally raise concerns for bystanders about what is sensed, retained, and stored~\cite{gallardo2023arprivacy}. Therefore, we treat wearable interaction as complementary to vehicle motion, and we neither claim nor intend to replace it.

\section{The Talking with Cars System}
\label{sec:system}
The \textit{Talking with Cars} interaction loop begins with \ac{ar} information about the approaching vehicle. \revised{A spoken stop request is relayed to the vehicle for a decision. When the vehicle yields, the \ac{ar} headset displays its response and the pedestrian can observe its motion. The pedestrian remains responsible for judging when to cross.} 
This system gives the pedestrian initiative without implying that the pedestrian has assumed control of the vehicle.

The preceding online survey ($N=124$)~\cite{clerigo2026evaluating} presented a pedestrian--\ac{av} encounter scenario, and the sample was predominantly young and Portuguese. Participants rated six \ac{ar} interfaces for perceived clarity and five voice requests for perceived applicability on 7-point scales, and subsequently ranked the alternatives within each modality. These findings informed the candidate selection in this work.

\subsection{\acl{ar} feedback from \aclp{av}}
\label{subsec:ar-feedback} 

\begin{figure}[h]
  \centering
  \includegraphics[width=\linewidth]{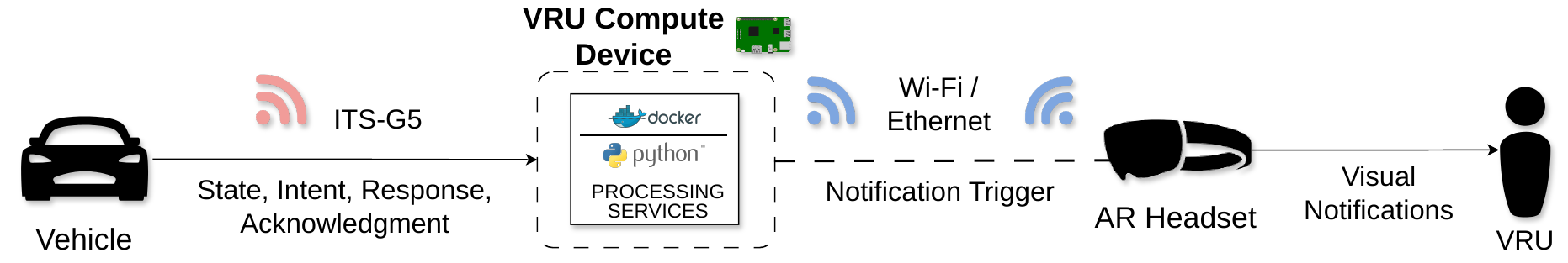}
  \caption{\label{fig:ar-architecture} \revised{Translating \ac{v2x} into human-readable \acs{ar} feedback. The compute device receives the vehicle messages and triggers the headset notification.}}
\end{figure}

\revised{\autoref{fig:ar-architecture} shows the vehicle-to-pedestrian path. The vehicle's \ac{obu} sends \ac{v2x} messages over ITS-G5, over the 5\,GHz radio technology specified by ETSI~\cite{etsig5}. A pedestrian-carried compute device receives the messages through Vanetza-NAP~\cite{vanetzanap} and triggers the headset notification over a local connection. \Acp{cam} carry vehicle state and \acp{denm} carry event notifications.}

The study application was developed in Unity for the Microsoft HoloLens~2. Inspired by Tabone et al.'s~\cite{tabone2021towards} head-up display concept, the notification followed the pedestrian's head orientation. The billboard-style cue occupies the top center of the field of view. The intended placement is approximately one meter ahead and 10\,cm above the central viewing line, keeping the lower field unobstructed for walking and the road and vehicle visible beneath the message~\cite{textposition}. The display used 34-point white Montserrat text on a high-contrast colored plate. 

\begin{figure}[h]
    \centering
    \subfloat[Vehicle Approaching ]{%
        \includegraphics[width=0.55\linewidth]{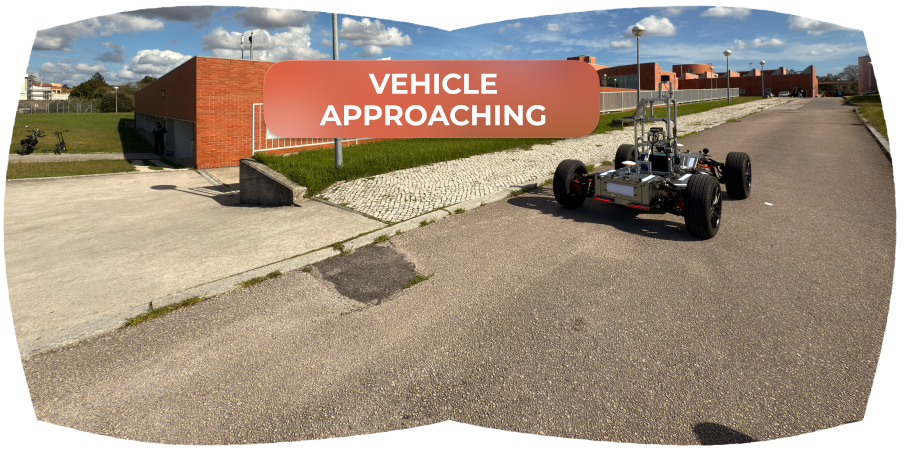}
        \label{subfig:vehicle-approaching}
    }
    \hfil
    \subfloat[Yielding to Cross]{%
        \includegraphics[width=0.55\linewidth]{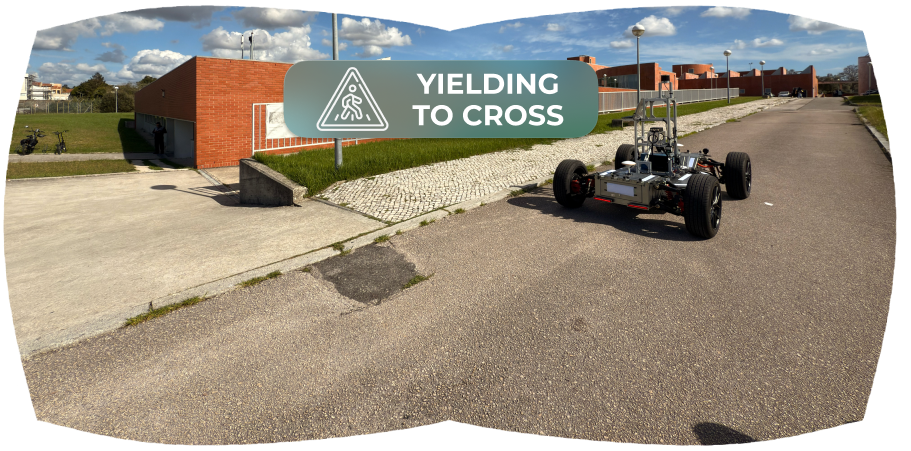}
        \label{subfig:yielding}
    }
    \caption{Illustration of \acs{ar} interfaces presented in the user study.}
    \label{fig:ar-interfaces}
\end{figure}

Among the six survey candidates, \textsc{Vehicle Approaching} received the highest perceived-clarity ratings. We selected it because it communicates the vehicle's state without directing a pedestrian action. When the vehicle approached the participant's path, the headset displayed the cue in \autoref{subfig:vehicle-approaching}, with a one-second 800~Hz tone. The warning cleared when the vehicle stopped. The wording communicated vehicle state rather than giving the pedestrian permission or guaranteeing that crossing was safe. 
Since the interface should not instruct the vehicle to stop, we did not add a stop sign to the cue. 

When a vehicle acted on a stop request, the headset displayed \textsc{Yielding to Cross} (see \autoref{subfig:yielding}), providing an acknowledgment to the user. Although intended to describe the responding vehicle, the phrase can also be read as a crossing invitation. Its implications for reliance are considered in the discussion. 

\subsection{From human speech to vehicle action}
\begin{figure}[h]
  \centering
  \includegraphics[width=\linewidth]{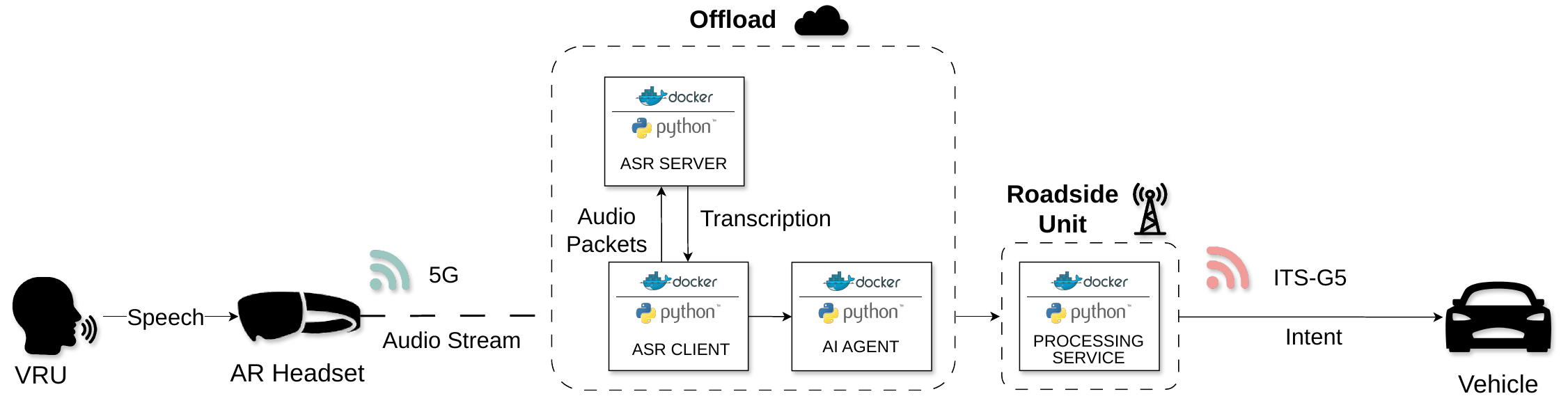}
  \caption{\revised{Speech-to-vehicle-action architecture. In the offloaded configuration, 5G carries the audio stream to the speech service. The roadside unit relays the recognized intent to the vehicle over ITS-G5.}}
  \label{fig:speech-architecture}
\end{figure}

\autoref{fig:speech-architecture} shows the speech-to-vehicle-action pipeline. The HoloLens~2's microphones capture the user's speech, which the HoloLens~2 Sensor Streaming library \cite{hl2ss}\footnote{\url{https://github.com/jdibenes/hl2ss}} sends to the recognition service.

This audio stream is wirelessly offloaded to a continuous recognition service that uses WhisperLive, Faster-Whisper, and voice-activity detection~\cite{whisper,whisperlive,fasterwhisper,SileroVAD}. Rasa maps the transcribed text to a stop intention~\cite{rasa,bunk2020diet}. 

The online survey compared five candidate \revised{spoken} requests. \textsc{Stop} and \textsc{Slow Down} received the highest applicability ratings, and 67.7\% of participants ranked \textsc{Stop} first. We selected \textsc{Stop} as the single active intent in the situated study. We support different variations including ``Car, stop'', ``Please, car, stop'', ``Hey, car, stop'', ``Car, stop right now'', among others. This intent is relayed to the vehicle via connected infrastructure using vehicular communications.

\revised{The processing service encodes the recognized stop intent in a \ac{denm}~\cite{ETSIdenm}. A \ac{rsu} transmits it to the vehicle's \ac{obu} over ITS-G5. The vehicle decides whether it can yield, and a yielding response reaches the headset through the path in \autoref{subsec:ar-feedback}.}

\subsection{Controlled Technical Evaluation}
Delays in \revised{speech} interactions can leave users in a state of uncertainty on whether the system has understood them~\cite{funk2020voicedelay,sogemeier2024latency}. Consequently, we compared local and server-based speech processing~\cite{clerigo2026evaluating}. In controlled experiments, speech-to-intent processing achieved a mean 366\,ms locally and 440\,ms with server offloading.

\begin{figure}[h]
    \centering
    \includegraphics[width=\linewidth]{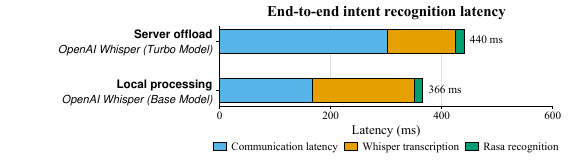}
    \caption{Mean speech-to-intent processing times for local processing and a nearby server. The stacked bars separate communication, speech transcription, and intent recognition.}
    \label{fig:speech-latency}
\end{figure}

As \autoref{fig:speech-latency} shows, the server transcribes speech faster, but the additional communication overhead of cellular communications dominated the overall response time. Using text-to-speech generated utterances corresponding to the Rasa training data, we measured a word error rate of 2.9\% and a character error rate of 1.6\%, when offloaded to a server, compared with 7.0\% and 5.5\% locally. These configurations differed in the recognition model, using the most appropriate model for the given hardware on hand.

A previous evaluation of the vehicle-to-\ac{ar} communication path reported a maximum delay of 110\,ms under similar conditions~\cite{clerigo2025noms}. This is below the 300\,ms reference threshold set by the European Telecommunications Standards Institute for collision-related road applications. Research on in-vehicle voice assistants recommends response timings within 0--2\,s, with 250\,ms receiving the highest ratings~\cite{funk2020voicedelay}. Our system falls within that range, albeit in a very different and more crucial scenario than in-vehicle interaction.

This prototype is constrained by headset audio streaming delay and current limitations of mobile computing hardware. Nevertheless, it allows us to investigate this novel system that enables pedestrians to use spoken requests and interpret an \ac{av}'s response. Widespread deployment would require further prototype improvements and validation of recognition reliability in varied traffic conditions.

\section{Outdoor User Study}
\label{sec:study}
We evaluated how people experienced three interaction configurations during a crossing encounter with a physical \ac{av}. The research questions were: 
\begin{itemize}
    \item \textbf{RQ1.} How do self-perceived workload, perceived safety, and overall \ac{tia} scores differ when 
    pedestrians receive AR feedback versus no \ac{ar} feedback during an \ac{av} encounter?
    \item \textbf{RQ2.} 
    \revised{How does workload, perceived safety, \ac{tia}, and usability compare between the approach warning alone and the same warning with a spoken stop request and yielding acknowledgment?}
    \item \textbf{RQ3.} How does the distance at spoken stop requests compare to the \ac{av}'s normal stopping distance?
\end{itemize}

\subsection{Setting and apparatus}
\label{study-apparatus}
The study took place during two daytime sessions on a restricted campus road beside the Instituto de Telecomunicações at the University of Aveiro, within the Aveiro Tech City Living Lab~\cite{atcll}. This site excluded unrelated traffic while retaining outdoor conditions such as ambient sound, curbs, a crosswalk, and the approach of a physical \ac{av}. The vehicle was a PIXKIT 2.0\footnote{\url{https://www.pixmoving.com/pixkit}} autonomous driving development platform equipped with \revised{\ac{obu} with ITS-G5 communication}.

\begin{figure}[h]
    \centering
    \includegraphics[width=\linewidth]{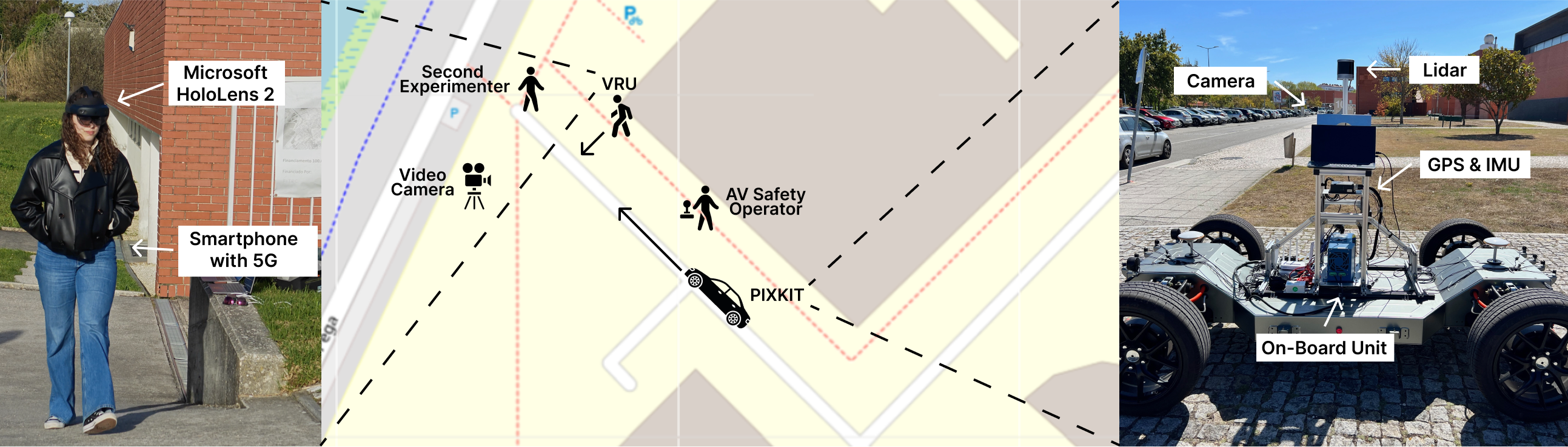}
    \caption{\label{fig:user-study-setup}Outdoor user study setup. A participant (left) wearing the Microsoft HoloLens~2 and carrying a compute device encounters a PIXKIT 2.0 \acs{av} (right). The diagram shows the crossing area, vehicle path, recording camera, and experimenter positions.}
\end{figure}

\autoref{fig:user-study-setup} shows the trial site, participant equipment, and vehicle hardware. The vehicle approached in the nearest lane along an approximately 25\,m segment at a low speed cap of about 10\,km/h. A second experimenter coordinated the pedestrian task from the end of the road, and a video camera recorded the encounter. To minimize participant risk, an on-site \ac{av} safety operator remained on the sidewalk, capable of overriding the vehicle and performing an emergency stop in case of malfunction or a dangerous crossing. A stationary wide-angle camera recorded the participant, the vehicle, and the experimenters for later behavioral measurements.

Participants wore a Microsoft HoloLens 2 headset in every condition and carried computing and communication devices. Headset brightness was set to its maximum to ensure good outdoor visibility. 

\subsection{Design and participants}
\label{study-design}
We recruited twenty participants (seven female and thirteen male) around the university campus, primarily through social contacts. Participants were between 20 and 30 years ($M=24.1$;$SD=2.7$), and all described their role as students or researchers. Nine participants reported wearing prescription glasses. Three had taken part in a previous 
related study. \ac{ati}~\cite{ati} was medium to high ($M=4.14$;$SD=0.48$ on a 1--6 scale), and a value of Cronbach’s alpha was 0.68. Familiarity with \ac{vr} and \ac{ar} technologies (see \autoref{app:demographics}) was moderate ($M=2.75$;$SD=1.02$, 1--5 scale). Two participants reported never using it, thirteen reported having tried it once or twice, four reported occasional use (a few times per year), and one reported frequent use (weekly or more often). 

The within-subject design made each participant complete one analyzed crossing per condition (20 per condition, 60 total). The order of the tasks performed by each participant was randomized to reduce learning effects. 
\revised{\autoref{tab:conditions} describes the conditions. In No \ac{ar} and \ac{ar}, the vehicle began braking at a randomly selected distance of 5--15\,m from the crossing point. In \ac{ar} and Voice, the headset presented the approach warning and tone at 18\,m. In Voice, the spoken request (e.g., ``Car, stop'') replaced the preset braking trigger, and yielding was acknowledged on the headset. The \ac{ar} condition retained the warning-only design used previously with a connected, human-driven vehicle~\cite{clerigo2024safearcross}.}

The No \ac{ar} condition retained wearing the headset but provided no output. This equipment is constant across all conditions, turning the No \ac{ar} condition into a baseline condition.

\begin{table}[h]
\caption{The three within-subject configurations. All participants wore the headset in every condition.}
\label{tab:conditions}
\small
\resizebox{\linewidth}{!}{%
\begin{tabular}{llll}
\toprule
Condition & Headset output & Pedestrian input & Yielding protocol \\
\midrule
No \acs{ar} & None & None & \makecell[l]{\revised{Braking onset at}\\\revised{random} distance, 5--15\,m} \\
\acs{ar} & \makecell[l]{Approach notification\\and tone} & None & \makecell[l]{\revised{Braking onset at}\\ \revised{random} distance, 5--15\,m} \\
Voice & \makecell[l]{Approach notification,\\tone, and yielding feedback} & \makecell[l]{Spoken stop\\request} & \makecell[l]{Request-initiated\\interaction} \\
\bottomrule
\end{tabular}%
}
\end{table}

\subsection{Procedure and measures}
Participants were briefed on the system’s characteristics and crossing task \revised{, and were informed that participation was voluntary and that they could withdraw at any time. Verbal consent was obtained from each participant for video recording and for sharing anonymized data from the trials. Participants then completed} a questionnaire dedicated to characterizing the audience’s demographics relating to age group, gender, technology affinity, profession, whether the participant wears prescription glasses, and familiarity with \ac{vr} and \ac{ar} technologies.

\revised{Before the \ac{ar} and Voice trials, the experimenter triggered the audiovisual warning so participants could see and hear it in place. For Voice, the experimenter also gave examples of stop requests, including ``Car, stop'' and ``Please, car, stop.''.} Participants were instructed to wait on the sidewalk for a signal from the second experimenter, and then cross when they felt confident and safe to do so. In the No \ac{ar} condition, there was no interaction system, and the vehicle stopped at a randomized position. For the \ac{ar} and Voice conditions, as the vehicle approaches, it sends an approaching notification \revised{\textsc{Vehicle Approaching}} (see \autoref{subsec:ar-feedback}), which the \ac{ar} application translates to a user visual notification (see \autoref{subfig:vehicle-approaching}). \revised{In the Voice condition, they could request the vehicle to stop after receiving the approaching warning. 
When the vehicle yielding the headset displayed \textsc{Yielding to Cross} (see \autoref{subfig:yielding}).} Participants completed a questionnaire on a smartphone after each condition and a final questionnaire with open-ended questions (\autoref{app:interview}).

The post-condition questionnaires included a six-dimension raw NASA Task Load Index (NASA-TLX)~\cite{nasatlx} scores to measure the self-perceived workload imposed by each task, a single 0--100 self-reported feeling of safety item~\cite{slider}, and K\"{o}rber's 19-item \ac{tia} questionnaire~\cite{korber2018trust} spanning six subscales. Participants also rated the two interactive interfaces using the \ac{sus}~\cite{brooke1996sus,lewis2018sus}.

NASA-TLX items were converted to a 0--100 slider using $(\mathrm{position}-1)\times5$ and averaging all dimensions with equal weights. \ac{sus} used the standard odd/even scoring rule. For the overall \ac{tia} score, we \revised{reverse-scored} Items 5, 7, 10, 15, and 16, \revised{averaged all 19 items, and transformed the mean to 0--100 using $25(\bar{x}-1)$. 
The developer documentation\footnote{\url{https://github.com/moritzkoerber/TiA_Trust_in_Automation_Questionnaire}} identifies the meaning of a total score as an open measurement question. Internal consistency alone cannot validate it as a measure of trust~\cite{kohn2021measurement}. We therefore use the exploratory subscales to identify which judgments differed.}

Additionally, four objective metrics were collected: \revised{vehicle distance from the crossing point; (2) interval of head orientation toward the vehicle}; (3) interval from vehicle standstill to crossing initiation; and (4) crossing duration, with the latter three being extracted from video recording. In the No \ac{ar} and \ac{ar} scenarios, 
\revised{vehicle distance was recorded at braking onset, which occurred at a randomly selected distance from the crossing point. In the Voice condition, distance was recorded both when the pedestrian requested a stop and when the vehicle began braking.}

\subsection{Behavioral measurements}
\label{sec:behavioral}
\revised{One researcher reviewed each recording from the trials. The trial window spans from the experimenter's signal to start the task until the participant's last foot crossed the far edge of the crosswalk. \emph{Vehicle-looking} duration is the cumulative time of the participant deliberately orienting their head towards the vehicle and excludes incidental movements such as adjusting the headset. Because eye gaze was not recorded, we used head orientation as a proxy for visual orientation toward the vehicle. One \ac{ar} trial with no vehicle-directed look was coded as zero. Eye movements were not recorded.}


The \emph{standstill-to-crossing interval} served as a temporal proxy for hesitation and was calculated as the timestamp at which the participant first lifted a foot to initiate crossing minus the timestamp at which the vehicle came to a complete stop. Thus, negative values indicate that the participant initiated crossing before the vehicle had fully stopped. \emph{Crossing duration} was measured from the same first-foot-lift event until the participant's last foot had passed the opposite edge of the crosswalk.

Behavioral measurements were compared across repeated within-participant conditions using Friedman tests. These rank-based tests did not require normally distributed outcomes. Omnibus p-values were estimated using 99,999 permutations and adjusted using the Holm procedure across the measures. Pairwise comparisons used two-sided Wilcoxon signed-rank tests, accounting for tied ranks and excluding zero differences. Holm correction was applied separately across all omnibus tests and across all pairwise behavioral contrasts.


\section{Results}
\label{sec:results}
\begin{figure*}[h!]
    \centering
    \subfloat[Raw NASA-TLX]{%
        \includegraphics[width=0.26\linewidth]{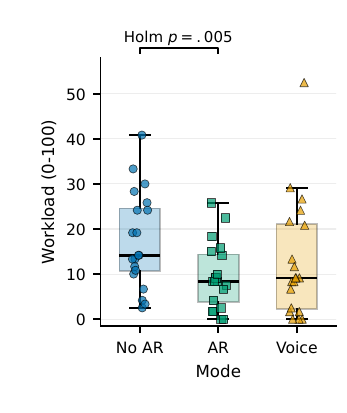}
        \label{subfig:nasa-tlx}
    }
    \hfil
    \subfloat[Perceived safety]{%
        \includegraphics[width=0.26\linewidth]{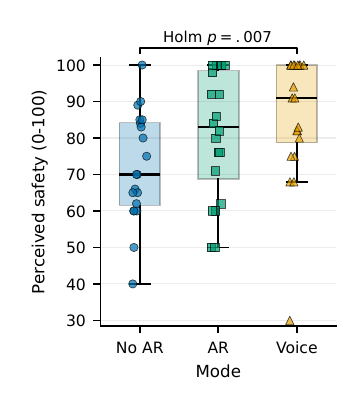}
        \label{subfig:perceived-safety}
    }
    \hfil
    \subfloat[Overall \acs{tia} score]{%
        \includegraphics[width=0.26\linewidth]{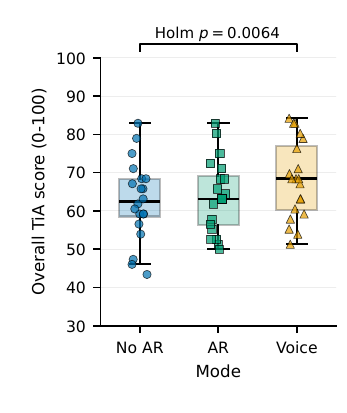}
        \label{subfig:tia}
    }
    \caption{Outcomes of Raw NASA-TLX (left), perceived safety (middle), and overall \acs{tia} (right). The workload was significantly reduced when only using \acs{ar} feedback. The perceived safety and \acs{tia} score were significantly higher when interacting with voice compared to the baseline.}
    \label{fig:subjective-outcomes}
\end{figure*}

\autoref{tab:outcomes} summarizes all primary outcomes. \autoref{fig:subjective-outcomes} shows three outcomes measured after every condition: raw NASA-TLX, perceived safety, and \ac{tia}. 

We analyzed these outcomes using tie-corrected Friedman tests. Significant omnibus effects ($\alpha=.05$) were followed by three two-sided pairwise Wilcoxon signed-rank comparisons, with Holm correction applied separately within each outcome. No correction was applied across the three primary omnibus tests. We report Kendall's $W$ for omnibus effects and matched-pairs rank-biserial correlations for pairwise contrasts. The NASA-TLX dimensions and \ac{tia} subscales were examined exploratorily, with Benjamini--Hochberg correction applied separately to each six-test family. Confidence intervals are unadjusted. \autoref{app:statistical-details} reports primary pairwise contrasts, exploratory NASA-TLX dimensions, and \ac{tia} subscales. \ac{sus} scores in \ac{ar} and Voice were compared using a paired $t$-test.

\begin{table}[h]
\caption{Primary outcomes, mean (SD). \acs{sus} was not administered in No \acs{ar}.}
\label{tab:outcomes}
\small
\resizebox{\linewidth}{!}{%
\begin{tabular}{lrrrl}
\toprule
Outcome & No \acs{ar} & \acs{ar} & Voice & Omnibus/test $p$ \\
\midrule
Raw NASA-TLX & 17.46 (10.63) & 9.46 (7.27) & 12.83 (13.12) & .001 \\
Perceived safety & 71.95 (14.96) & 80.95 (17.30) & 85.95 (17.45) & .023 \\
Overall TiA & 62.70 (10.35) & 63.82 (9.44) & 68.16 (10.21) & .014 \\
SUS & Not measured & 78.38 (15.07) & 77.00 (14.95) & .549 \\
\bottomrule
\end{tabular}%
}
\end{table}

\subsection{Perceived workload}
Raw NASA-TLX (see \autoref{subfig:nasa-tlx}) differed across conditions, $\chi^2(2)=13.82$, $p<.001$, Kendall's $W=.345$. Workload was descriptively highest in No AR ($M=17.46$, $SD=10.63$), lower in Voice ($M=12.83$, $SD=13.12$), and lowest in AR ($M=9.46$, $SD=7.27$). The descriptive mean \ac{ar}--No \ac{ar} difference was $-8.00$ points. Separately, the rank-based paired contrast was supported ($p_{\mathrm{Holm}}=.005$, $r_{rb}=-.779$). Voice did not establish a difference from No AR ($p_{\mathrm{Holm}}=.194$, $r_{rb}=-.437$) or AR ($p_{\mathrm{Holm}}=.221$, $r_{rb}=.326$).

The six exploratory NASA-TLX dimensions did not meet the Benjamini--Hochberg criterion under the primary reference distribution.

\subsection{Perceived safety and \acl{tia} scores}
Self-reported perceived safety differed significantly across conditions, $\chi^2(2)=7.51$, $p=.023$, $W=.188$. As shown in \autoref{subfig:perceived-safety}, perceived safety was lowest in No \ac{ar} ($M=71.95$, $SD=14.96$), higher in \ac{ar} ($M=80.95$, $SD=17.30$), and highest in Voice ($M=85.95$, $SD=17.45$). Pairwise comparisons showed significantly higher perceived safety in Voice than in No \ac{ar} ($p_{\mathrm{Holm}}=.007$, $r_{rb}=.778$). The difference between \ac{ar} and No \ac{ar} was not significant after Holm correction ($p_{\mathrm{Holm}}=.093$), nor was the difference between Voice and \ac{ar} ($p_{\mathrm{Holm}}=.173$).


\revised{Of the six exploratory \ac{tia} subscales, only Understanding/Predictability differed across conditions after correction ($q=.0357$). Its mean was 68.13 in No \ac{ar}, 70.00 in \ac{ar}, and 78.75 in Voice. Follow-up signed-rank tests, Holm-adjusted across the three pairs, supported Voice versus No \ac{ar} ($p=.0054$). The comparisons of Voice with \ac{ar} ($p=.0559$) and \ac{ar} with No \ac{ar} ($p=.7510$) did not reach the corrected threshold. The two-item Trust in Automation subscale also fell short of the omnibus threshold ($p=.1353$, $q=.2707$).}

\revised{The 19-item mean differed across conditions}, $\chi^2(2)=8.59$, $p=.014$, $W=.215$ (\autoref{subfig:tia}). Scores were highest in Voice ($M=68.16$, $SD=10.21$), followed by \ac{ar} ($M=63.82$, $SD=9.44$) and No \ac{ar} ($M=62.70$, $SD=10.35$) (see \autoref{subfig:tia}). Post-hoc comparisons revealed a significant increase for Voice compared to No \ac{ar} ($p_{\mathrm{Holm}}=.0064$, $r_{rb}=.797$). Neither \ac{ar} versus No \ac{ar} ($p_{\mathrm{Holm}}=.539$), nor Voice versus \ac{ar} ($p_{\mathrm{Holm}}=.100$) established a significant difference. \revised{The subscale results support a difference in perceived understanding and predictability, while a change in trust itself remains uncertain.}


Taken together, these results address \textbf{RQ1}. \revised{Participants reported lower workload with the approach warning than with the headset alone. Corrected pairwise comparisons did not establish a difference between these two conditions in perceived safety or the 19-item mean.}

\subsection{System usability}
\begin{figure}[h]
  \centering
  \includegraphics[width=.9\linewidth]{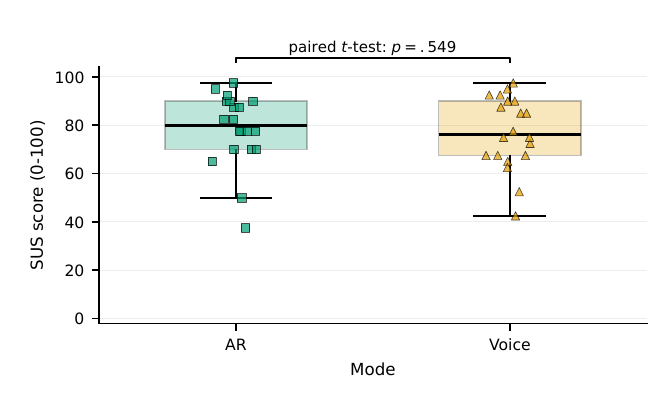}
  \caption{\acs{sus} was administered after \acs{ar} and Voice conditions. The paired comparison gives $p=.549$; no equivalence test was performed.}
  \label{fig:sus}
\end{figure}

\ac{sus} was administered only for the \ac{ar} and Voice conditions (see \autoref{fig:sus}). Both conditions achieved an \ac{sus} score evaluated as good~\cite{susrating}, with \ac{ar} achieving $M=78.38$;$SD=15.07$ and Voice $M=77.00$;$SD=14.95$. 

Because the paired \ac{sus} differences showed no marked departure from approximate normality based on the histogram, Q--Q plot, and Shapiro--Wilk test, we analyzed \ac{sus} using a paired $t$-test. The paired comparison showed no significant difference between \ac{ar} and Voice ($t(19) = 0.61, p=0.549$, $d_z=.136$). However, this is not evidence that both interfaces are equivalent~\cite {lakens2017equivalence}. Scale consistency was high in both conditions (\ac{ar} $\alpha=.854$; Voice $\alpha=.828$).

\subsection{Vehicle braking and speech requests}

\begin{figure}[h]
    \centering
    \subfloat[\revised{Distance at braking onset or request}]{%
        \includegraphics[width=0.46\linewidth]{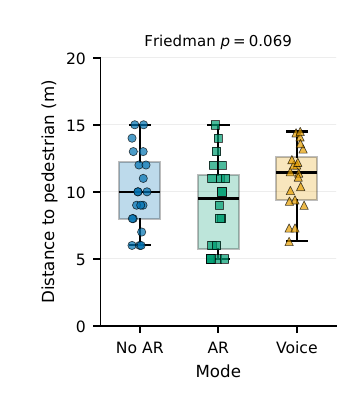}
        \label{subfig:request-braking}
    }
    \hfil
    \subfloat[\revised{Request and braking onset in Voice}]{%
        \includegraphics[width=0.5\linewidth]{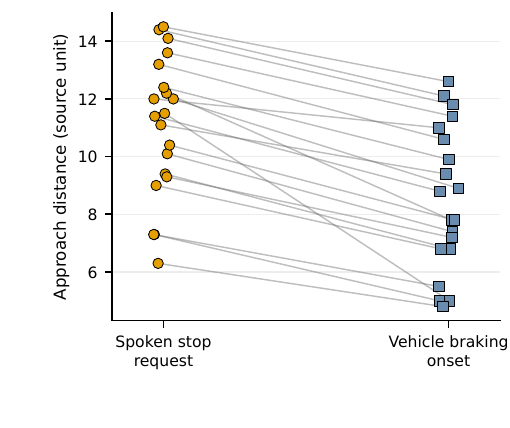}
        \label{subfig:distance-to-break}
    }
    \caption{Distances to the crossing point. Panel (a) compares the vehicle's \revised{braking-onset} in No \acs{ar} and \acs{ar} with its distance at the spoken stop request in Voice. Panel (b) connects each participant's distance at the request with the vehicle's distance at \revised{braking onset}.}
    \label{fig:braking}
\end{figure}

\revised{At braking onset, the vehicle was on average 10.15\,m ($SD=2.91$) from the crossing in No \ac{ar}, 9.05\,m ($SD=3.32$) in \ac{ar}, and 8.53\,m ($SD=2.51$) in Voice. In Voice, participants requested a stop at a mean distance of} 11.08\,m ($SD=2.42$). The \revised{vehicle traveled a mean of} 2.55\,m ($SD=1.15$\revised{, median 2.30\,m) between request and braking onset (\revised{\autoref{subfig:distance-to-break}}).}

The comparison of \revised{spoken} request distances with the \revised{braking-onset} distances in No \ac{ar} and \ac{ar} did not establish a difference (tie-corrected Friedman test $\chi^2(2)=5.34$, $p=.069$, Kendall's $W=.134$). Additional exploratory exact paired Wilcoxon comparisons with Holm correction across the three distance contrasts also provided no supported difference: \ac{ar} versus No \ac{ar}, $p_{\mathrm{Holm}}=.360$; Voice versus No \ac{ar}, $p_{\mathrm{Holm}}=.360$; and Voice versus \ac{ar}, $p_{\mathrm{Holm}}=.086$. Full contrasts appear in \autoref{tab:vehicle-protocol}.

\revised{The vehicle yielded in all 20 Voice trials. No request was refused or unfulfilled, no trial was repeated, and the safety operator did not intervene. Four participants explicitly reported saying the request again within a trial.}

Regarding \textbf{RQ3}, with the \ac{av} approaching at approximately 10\,km/h, participants requested the vehicle to stop at a mean distance of 11.08\,m and the closest request was made at 
6.3\,m. \revised{The comparison with the two conditions using a preset braking point did not establish a difference.}

\subsection{Vehicle-looking and crossing behavior}
\begin{figure*}[h]
\centering
\subfloat[Vehicle-looking interval]{
    \includegraphics[width=0.26\linewidth]{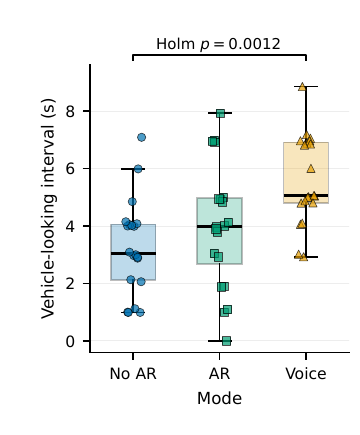}%
    \label{subfig:behavioral-gaze}
}
\hfill
\subfloat[Crossing initiation]{
    \includegraphics[width=0.26\linewidth]{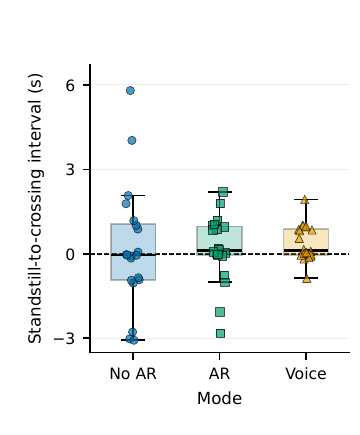}%
    \label{subfig:behavioral-initiation}
}
\hfill
\subfloat[Crossing duration]{
    \includegraphics[width=0.26\linewidth]{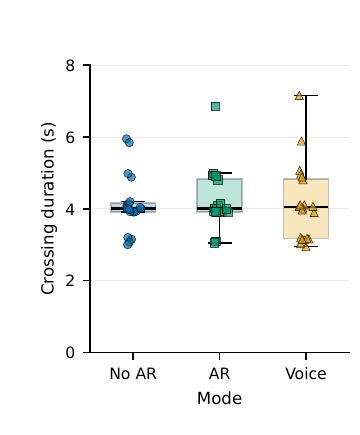}
    \label{subfig:behavioral-crossing}
}
\caption{Behavioral measurements across conditions. Jittered points show all individual observations. The dashed line at zero in panel~(b) marks vehicle standstill; negative values indicate crossing initiation before standstill.}
\label{fig:behavioral-outcomes}
\end{figure*}

\autoref{tab:behavioral-outcomes} summarizes the behavioral measurements. Vehicle-looking intervals differed across conditions (Friedman $Q(2)=12.40$, permutation $p=.0017$, $p_{\mathrm{Holm}}=.0050$, Kendall's $W=.310$). Voice condition produced longer looking intervals than No \ac{ar}: the paired mean difference was 2.35\,s and signed-rank $W=12$, $p_{\mathrm{Holm}}=.0012$, $r_{rb}=.886$). It also exceeded the values from the \ac{ar} condition by 1.61\,s, but this contrast did not survive correction across the nine behavioral comparisons ($p_{\mathrm{Holm}}=.120$). The \ac{ar}--No \ac{ar} contrast was not significant ($p_{\mathrm{Holm}}=1.000$). \autoref{fig:behavioral-outcomes} shows the distributions and individual observations, including one \ac{ar} trial with no looking toward the vehicle.

Neither the standstill-to-crossing interval ($Q(2)=0.90$) nor crossing duration ($Q(2)=0.73$) had significant differences across conditions (both $p_{\mathrm{Holm}}=1.000$).

\begin{table}[h]
\centering
\caption{Behavioral measurements in seconds, reported as mean (SD). Negative standstill-to-crossing intervals indicate initiation before the vehicle stopped.}
\label{tab:behavioral-outcomes}
\resizebox{\linewidth}{!}{%
\begin{tabular}{lrrr}
\toprule
Measure & No \acs{ar} & \acs{ar} & Voice \\
\midrule
Vehicle-looking interval & 3.27 (1.65) & 4.01 (2.17) & 5.62 (1.55) \\
Standstill-to-crossing interval & 0.19 (2.17) & 0.18 (1.20) & 0.40 (0.64) \\
Crossing duration & 4.11 (0.79) & 4.27 (0.82) & 4.14 (1.08) \\
\bottomrule
\end{tabular}%
}
\end{table}

We explored whether these behaviors were \revised{associated with the vehicle's distance from the crossing at braking onset}. 
A 1\,m greater within-participant distance \revised{at braking onset} was associated with a 0.22\,s later crossing start relative to standstill (95\% CI [0.09, 0.36], $p_{\mathrm{Holm}}=.0028$). This association did not survive correction in the sensitivity analysis with participant-clustered standard errors ($p_{\mathrm{Holm}}=.104$). No \revised{association with distance at braking onset} was established for looking interval or crossing duration, and no Voice request-distance association survived correction. 

The statistical analysis does not indicate any effect on the crossing duration, and the mean differences might be due to how far participants stopped from the crosswalk, effectively increasing the length of the path to be traversed. Likewise, the crossing initiation interval did not differ significantly, although its smaller spread in the \ac{ar} and Voice conditions suggests that participants’ crossing decisions were more consistent, which may be due to the \ac{ar} feedback.

The longer looking interval in Voice does not establish greater safety or trust. We observed that participants began observing the vehicle earlier when in the Voice condition, increasing the vehicle-looking interval. Whether this reflected monitoring of vehicle motion, anticipation of the cue to start speaking, or uncertainty about the response remains unresolved.

\subsection{Post-study questionnaire}
We used the post-study questionnaire (see \autoref{app:interview}) to explore participants' experiences beyond the standard measurements, using open-ended questions.

Regarding perceived control, eleven responses explicitly associated the ability to intervene with greater trust, confidence, comfort, or perceived safety. However, one participant did not feel personally safer, and another already felt confident when the vehicle operated autonomously. \revised{Six described a noticeable system delay or the need to speak again. Two recommended an early indication of the request status or the vehicle's intention to stop.}

Suggestions for wake words reinforced the use of phrases such as ``Hey car'' or just direct commands such as ``Stop''. Two participants explicitly valued protection against accidental activation. Three raised concerns that an extra activation phrase could delay an urgent request or be forgotten under stress. Another anticipated difficulty for less technically experienced users. 

Three participants reported crossing before the vehicle stopped in at least one trial. Among those, one trusted that the vehicle would stop, one considered its distance as being enough to cross, and one \revised{expected the spoken request to be understood without waiting for confirmation.}

In the 5-point disturbance item, the median response was 2 (interquartile range 1--3). Responses were concentrated toward the low-disturbance end, although three participants selected 4.

\section{Discussion}
\label{sec:discussion}
\subsection{\acsp{av} as situational companions}
\revised{Our system lets people address the vehicle} and receive a visual response through vehicle motion and \ac{ar} notifications. Therefore, we enable conversational agency. 
\revised{The first request-related headset cue indicated that the vehicle was yielding. Eleven participants associated the opportunity to intervene with confidence, comfort, trust, or perceived safety. These accounts show how a pedestrian can value the option to ask for a stop and still be unsure whether the vehicle heard the request.}

We use \emph{situational companionship} to describe this bounded form of reciprocal coordination. It is characterized by pedestrian initiative, explicit system feedback, and asymmetric authority: pedestrians can make requests, while the \ac{av} remains responsible for deciding whether and how to act. The notion, therefore, does not imply shared control or a persistent social relationship, but a temporary interactional relationship during a specific road encounter.

\revised{A receipt cue could tell the pedestrian that the system recognized the request, while a separate yielding cue could report the vehicle's decision. The former should make no promise about the maneuver as referenced by prior work~\cite{clark1991grounding,horvitz1999principles}.} 
In this work, we specifically target how people can initiate a request while the vehicle retains full operational control.


Because vehicles are treated as companions rather than instructable machines, users might make requests that they cannot fulfill \cite{nass1994computers,waytz2014mind}. Therefore, future designs should make the whole exchange visible, communicating both responsiveness and limits~\cite{lee2004trust,parasuraman1997humans}.

\subsection{The effects of speech-based interactions}
Compared with \ac{ar}, the Voice condition added a spoken stop request and yielding feedback, turning the interaction more active than the \ac{ar}-only condition. Workload was descriptively higher in Voice than \ac{ar}, although the direct contrast was not statistically supported. This direction is unsurprising because this condition introduces the additional action of speaking, a timing decision, and an expectation that the vehicle will acknowledge and respond to it.

At the same time, perceived safety was descriptively highest in the Voice condition, with the Voice--No \ac{ar} contrast being statistically supported. This suggests that we may have a trade-off between enabling pedestrian-initiated requests and interactional effort while providing a novel request--response exchange in connected and autonomous road traffic. However, perceived safety did not differ significantly between Voice and \ac{ar}, and the present design cannot determine whether the observed experience resulted from speech, acknowledgment, request timing, or expectations of vehicle compliance.

Regarding \textbf{RQ2}, the Voice condition did not achieve a statistical difference from the other two conditions for self-perceived workload, but it achieved the highest perceived safety and overall \ac{tia} score, with a statistical difference against the baseline condition. Nevertheless, according to the statistical analyses, there is no condition that was the best across all metrics.

\subsection{Comparative analysis}

\autoref{tab:comparison} places the \ac{sus} results against related \ac{ar} studies. The table distinguishes physical vehicles, simulated encounters, and a public-space \ac{ar} task without an \ac{av}.

\begin{table}[h!]
\caption{Descriptive comparison on the 0--100 SUS scale. Values are means (SD). Differences in task, sample, and control preclude ranking interface effects.}
\label{tab:comparison}
\centering
\small
\setlength{\tabcolsep}{3pt}
\begin{tabularx}{\columnwidth}{@{}
  >{\raggedright\arraybackslash}p{0.25\columnwidth}
  >{\raggedright\arraybackslash}X
  >{\raggedleft\arraybackslash}p{0.23\columnwidth}@{}}
\toprule
Study & Setting and interaction & SUS \\
\midrule
This study (N=20)
  & Restricted outdoor road; physical \acs{av}; approach \acs{ar}/speech with \acs{ar}
  & 78.38 (15.07)\newline77.00 (14.95) \\
\addlinespace
Clérigo et al.~\cite{clerigo2024safearcross} (N=20)
  & Outdoor physical vehicle; collision warning/virtual traffic lights
  & 84.50 (11.63)\par83.75 (10.37) \\
\addlinespace
Prattico et al.~\cite{prattico2021comparing} (N=12)
  & Immersive \acs{vr}; simulated vehicles; six interface configurations
  & 76.1--90.6\par(range of means) \\
\addlinespace
Vergari et al.~\cite{vergari2023exploring} (N=25)
  & Outdoor smartphone \acs{ar}; point-of-interest task; no \acs{av} interaction
  & 86.00 (6.20) \\
\bottomrule
\end{tabularx}
\end{table}

The online survey~\cite{clerigo2026evaluating} and this situated study provide different contributions. While the survey established which candidate interactions participants perceived as clear or applicable in the imagined encounter, the present work studies the user experience and behavior with selected candidates in a real \ac{av} encounter.

The \ac{sus} scores observed in the present study were numerically lower than those reported by Clérigo et al.~\cite{clerigo2024safearcross}, who found mean scores of 84.50 and 83.75 for their two \ac{ar} interfaces, compared with 78.38 for \ac{ar} and 77.00 for Voice in our study. While these scores were derived using the same standard \ac{sus} scoring procedure, differences in the interfaces, tasks, study settings, participants, and samples preclude direct cross-study conclusions about relative usability. The prior results, therefore, serve only as a descriptive reference point.

\revised{The workload result corroborates the findings from SafeARCross~\cite{clerigo2024safearcross}. In that study, pedestrians reported lower workload with visual warnings from a connected, human-driven vehicle than without them. We observed the same direction with the approach warning from an autonomous vehicle (9.46 versus 17.46). Adding the request and yielding acknowledgment did not establish a further workload reduction.} 

Prattico et al.'s six interface means ranged from 76.1\% to 90.6\% in \ac{vr}, where participants walked physically but encountered simulated vehicles~\cite{prattico2021comparing}. Vergari et al.'s outdoor smartphone-\ac{ar} task scored 86.00\%, but studied point-of-interest markers, which are not as directly mapped into our scenario \cite{vergari2023exploring}.

The present study brought pedestrian input, headset feedback, wireless communications, and a physical \ac{av} into an outdoor trial, standing out from Wizard-of-Oz experiments \cite{rothenbucher2016ghost} and simulation-based \ac{vr}/\ac{mr} studies~\cite{tran2023simulating,mrhazardnotifications}.

\subsection{Limitations}
Several limitations remain in this work. The deployed phrase \textsc{Yielding to Cross} may also sound like permission. Research on reassuring \acp{ehmi} warns that a confident message may lead to overtrust in a system~\cite{hollander2019overtrust,lee2025notalways}. Therefore, future work should test different types of wording to identify the vehicle's action and create new techniques to make the scope more explicit.

The word ``Car'' may hinder future addressability in a crossing scenario with multiple vehicles. While wearer-specific audio and screens may help direct information to the user, they do not solve the vehicle selection problem. Research on scalable road traffic communication identifies the broader problem~\cite{colley2020design,colley2023scalability,lyu2024scalable}. A future interface should expose which vehicle is listening and which one responded.

\revised{Repeating a spoken request consumes time while the vehicle approaches. Responses to a refused or unrecognized request, including whether participants would wait or cross, remain untested.} Additionally, this design cannot assume that every pedestrian will speak in the same way, since accent, language differences, noise, and social guidelines may hinder the use of speech~\cite{koenecke2020racial,pradhan2018accessibility}. Therefore, a gesture or an accessible non-speech input may provide alternatives to this modality.

The small sample size and recruitment of Portuguese participants limit the demographic and cultural generalizability of the findings. All participants were students or researchers aged 20–30, and reported medium-to-high affinity for technology, which may further bias responses toward greater acceptance of novel \ac{ar} and \revised{speech} 
interaction technologies than would be observed in a broader pedestrian population.

Finally, the restricted road, low speed, safety operator, and visible experimenters shaped the task. These are necessary components of a controlled user study, but such conditions affected the participants' ability to behave as they would really do in a real outdoor daily scenario.

\section{Conclusions and future work}
\revised{We proposed a wearable interface that lets pedestrians request a stop from a physical \ac{av}, enabled by \ac{v2x} communications. The vehicle retains the authority over the maneuver.} The interaction was evaluated in a user study (N=20) conducted within a realistic setting at the Aveiro Tech City Living Lab.  The following demonstration video\footnote{\url{https://youtu.be/8pRecHDAjEU}} 
showcases the Talking With Cars system in action in the real world.



Our findings show that introducing pedestrian initiative changes the interaction with an \ac{av} beyond simply adding another feedback modality. Providing \ac{ar} approach information reduced self-perceived workload relative to the baseline condition. \revised{The configuration with spoken requests and yielding feedback produced higher self-perceived safety and higher exploratory Understanding/Predictability scores than the baseline. Its direct comparison with the approach warning did not establish an advantage on these measures.}


This agency also introduced interactional demands. Participants valued being able to intervene, but reported uncertainty about whether their request had been understood and how quickly the vehicle would respond. 
\revised{A next step is to test whether acknowledging receipt before signaling yielding resolves that uncertainty. To support reproducibility, the analysis scripts, study questionnaires, scoring procedures, anonymized participant responses, and the Microsoft HoloLens~2 Unity application are publicly available in this repository\footnote{\url{https://github.com/nap-it/Talking-with-Cars}}.}

\section*{Acknowledgments}
This work was supported by the EU’s HE research and innovation programme HORIZON-JU-SNS-2023 under the 6G-PATH project (Grant No. 101139172). The views expressed in this contribution are those of the authors and do not necessarily represent the project nor the Commission.
\section*{Ethics statement}
This work involved human subjects in its research. The authors confirm that all human subject research procedures and protocols are exempt from review board approval.

\appendix

\section{Detailed Statistical Results}\label{app:statistical-details}
This appendix separates the primary outcome contrasts from exploratory dimension- and subscale-level analyses. The label \emph{primary} denotes the analysis tier used in this manuscript and does not imply preregistration. Pairwise tests were interpreted after significant omnibus tests for Raw NASA-TLX, perceived safety, and \ac{tia} questionnaire; \ac{ar}--Voice was the sole available \acs{sus} comparison because \acs{sus} was not administered in No \ac{ar}. Holm adjustment was applied separately within the three follow-ups for each significant outcome; omnibus tests across distinct constructs were not treated as one multiplicity family. Exploratory families use Benjamini--Hochberg false-discovery-rate adjustment within each six-test family.

\begin{table}[H]
\centering
\caption{Primary paired contrasts. Follow-up contrasts were conducted for Raw NASA-TLX, perceived safety, and \ac{tia} questionnaire after their significant omnibus tests.}
\label{tab:pairwise-contrasts}
\small

\resizebox{\linewidth}{!}{%
\begin{tabular}{llrrlrrpl}
\toprule
Outcome & Contrast & Mean diff [95\% CI] & Statistic & Raw $p$ & Holm $p$ & Effect [95\% CI] \\
\midrule
\makecell[l]{Raw\\NASA-TLX} & \acs{ar}--No \acs{ar} & $-8.00$ [$-12.08$, $-3.96$] & $W=21.0$ & .0016 & .0047 & $r_{rb}=-.779$ [$-1.000$, $-.425$] \\
 & Voice--No \acs{ar} & $-4.62$ [$-10.71$, $1.33$] & $W=53.5$ & .0968 & .1936 & $r_{rb}=-.437$ [$-.882$, $.064$] \\
 & Voice--\acs{ar} & $3.38$ [$-1.12$, $8.25$] & $W=64.0$ & .2211 & .2211 & $r_{rb}=.326$ [$-.195$, $.762$] \\
\midrule
\makecell[l]{Perceived\\safety} & \acs{ar}--No \acs{ar} & $9.00$ [$0.80$, $17.40$] & $W=34.5$ & .0463 & .0925 & $r_{rb}=.549$ [$.044$, $.912$] \\
 & Voice--No \acs{ar} & $14.00$ [$6.65$, $21.45$] & $W=19.0$ & .0023 & .0068 & $r_{rb}=.778$ [$.404$, $.978$] \\
 & Voice--\acs{ar} & $5.00$ [$-1.40$, $11.80$] & $W=35.5$ & .1733 & .1733 & $r_{rb}=.408$ [$-.165$, $.936$] \\
\midrule
\acs{tia} & \acs{ar}--No \acs{ar} & $1.12$ [$-2.50$, $4.67$] & $W=63.0$ & .5393 & .5393 & $r_{rb}=.176$ [$-.368$, $.699$] \\
 & Voice--No \acs{ar} & $5.46$ [$2.24$, $8.42$] & $W=15.5$ & .0021 & .0064 & $r_{rb}=.797$ [$.397$, $1.000$] \\
 & Voice--\acs{ar} & $4.34$ [$1.05$, $8.03$] & $W=25.5$ & .0499 & .0997 & $r_{rb}=.575$ [$.039$, $.922$] \\
\midrule
\acs{sus} & \acs{ar}--Voice & $1.38$ [$-3.34$, $6.09$] & $t(19)=0.610$ & .5491 & --- & $d_z=.136$ [$-.299$, $.671$] \\
\bottomrule
\end{tabular}%
}
\begin{minipage}{0.98\linewidth}\footnotesize
Differences and effect signs are oriented as $A-B$. $W$ is the exact paired signed-rank statistic and $r_{rb}$ is the matched-pairs rank-biserial correlation. Holm adjustment was applied separately to the three contrasts within each significant Raw NASA-TLX, perceived-safety, \acs{tia} family. Mean difference and effect-size intervals are unadjusted 10,000-resample participant-bootstrap percentile intervals, except that the \acs{sus} mean difference interval is the paired-$t$ interval. The \revised{two-item} \acs{tia} subscale had no pairwise follow-ups because its omnibus test was not significant ($p=.135$).
\end{minipage}
\end{table}

\begin{table}[H]
\centering
\caption{Exploratory Raw NASA-TLX dimension descriptives and repeated-measures omnibus tests.}
\label{tab:exploratory-tlx}
\small

\resizebox{\linewidth}{!}{%
\begin{tabular}{llllrrrr}
\toprule
Dimension & No \acs{ar} & \acs{ar} & Voice & $Q(2)$ & Raw $p$ & \acs{bh} $q$ & Kendall's $W$ \\
\midrule
\makecell[l]{Mental\\demand} & \makecell[l]{15.50 (11.80);\\15.00 [20.00]} & \makecell[l]{8.75 (9.98);\\5.00 [16.25]} & \makecell[l]{10.75 (11.50);\\7.50 [20.00]} & 6.880 & .0321 & .0962 & .172 \\
\makecell[l]{Physical\\demand} & \makecell[l]{8.75 (6.86);\\10.00 [5.00]} & \makecell[l]{9.75 (12.08);\\7.50 [12.50]} & \makecell[l]{10.50 (12.24);\\10.00 [20.00]} & 1.385 & .5004 & .6005 & .035 \\
\makecell[l]{Temporal\\demand} & \makecell[l]{17.00 (14.09);\\15.00 [20.00]} & \makecell[l]{16.50 (15.74);\\12.50 [17.50]} & \makecell[l]{15.00 (16.54);\\12.50 [20.00]} & 2.586 & .2744 & .4116 & .065 \\
Performance & \makecell[l]{23.75 (31.58);\\7.50 [31.25]} & \makecell[l]{5.00 (6.88);\\0.00 [10.00]} & \makecell[l]{21.00 (31.56);\\2.50 [32.50]} & 3.226 & .1993 & .3986 & .081 \\
Effort & \makecell[l]{15.75 (21.96);\\7.50 [20.00]} & \makecell[l]{8.75 (11.80);\\5.00 [11.25]} & \makecell[l]{8.75 (12.76);\\2.50 [15.00]} & 0.691 & .7079 & .7079 & .017 \\
Frustration & \makecell[l]{24.00 (22.69);\\17.50 [17.50]} & \makecell[l]{8.00 (13.61);\\5.00 [11.25]} & \makecell[l]{11.00 (19.71);\\2.50 [15.00]} & 9.433 & .0089 & .0537 & .236 \\
\bottomrule
\end{tabular}%
}
\begin{minipage}{0.98\linewidth}\footnotesize
Condition cells report mean (SD); median [IQR] on the corrected 0--100 response-position scale. $Q$ is the Friedman statistic. \ac{bh} adjustment controls the false-discovery rate across the six exploratory dimension tests. No dimension met the $q<.05$ criterion; therefore, no dimension-level pairwise follow-ups were interpreted. In particular, the overall workload result should not be attributed to a single dimension.
\end{minipage}
\end{table}

\begin{table}[H]
\centering
\caption{Exploratory \acs{tia} subscale descriptives and repeated measures omnibus tests.}
\label{tab:exploratory-tia}
\small
\resizebox{\linewidth}{!}{%
\begin{tabular}{llllrrrr}
\toprule
Subscale & No \acs{ar} & \acs{ar} & Voice & $Q(2)$ & Raw $p$ & \acs{bh} $q$ & Kendall's $W$ \\
\midrule
\makecell[l]{Reliability/\\Competence} & \makecell[l]{66.25 (11.62);\\66.67 [16.67]} & \makecell[l]{68.13 (12.84);\\64.58 [14.58]} & \makecell[l]{73.96 (14.55);\\70.83 [21.88]} & 5.444 & .0657 & .1972 & .136 \\
\makecell[l]{Understanding/\\Predictability} & \makecell[l]{68.13 (17.78);\\71.88 [18.75]} & \makecell[l]{70.00 (17.40);\\75.00 [31.25]} & \makecell[l]{78.75 (16.52);\\81.25 [23.44]} & 10.246 & .0060 & .0357 & .256 \\
Familiarity & \makecell[l]{20.00 (24.47);\\12.50 [25.00]} & \makecell[l]{16.25 (26.93);\\6.25 [15.63]} & \makecell[l]{18.13 (28.53);\\6.25 [25.00]} & 1.902 & .3863 & .5794 & .048 \\
\makecell[l]{Intention of\\Developers} & \makecell[l]{91.88 (14.78);\\100.00 [12.50]} & \makecell[l]{92.50 (11.75);\\100.00 [12.50]} & \makecell[l]{92.50 (14.28);\\100.00 [6.25]} & 0.069 & .9661 & .9661 & .002 \\
\makecell[l]{Propensity to\\Trust} & \makecell[l]{49.58 (13.91);\\50.00 [18.75]} & \makecell[l]{51.25 (13.32);\\50.00 [16.67]} & \makecell[l]{52.08 (12.93);\\50.00 [16.67]} & 0.510 & .7750 & .9300 & .013 \\
\makecell[l]{Trust in\\Automation} & \makecell[l]{74.38 (15.43);\\75.00 [15.63]} & \makecell[l]{76.25 (13.99);\\75.00 [3.13]} & \makecell[l]{79.38 (13.62);\\75.00 [12.50]} & 4.000 & .1353 & .2707 & .100 \\
\bottomrule
\end{tabular}%
}
\begin{minipage}{0.98\linewidth}\footnotesize
Condition cells report mean (SD); median [IQR] on the 0--100 subscale range. $Q$ is the Friedman statistic. \acs{bh} adjustment controls the false-discovery rate across the exploratory subscale tests. Only Understanding/Predictability met the exploratory $q<.05$ criterion. The named \acs{tia} questionnaire used is the two-item subscale (Items 9 and 14), not the 19-item multidimensional aggregate.
\end{minipage}
\end{table}

\begin{table}[H]
\centering
\caption{Exploratory contrasts between braking distance in No \acs{ar} and \acs{ar}, and the spoken stop request in Voice.}
\label{tab:vehicle-protocol}
\small
\resizebox{\linewidth}{!}{%
\begin{tabular}{lllllll}
\toprule
Contrast & Mean diff & Median [IQR] & Statistic & Raw $p$ & Holm $p$ & Effects\\
\midrule
\acs{ar}--No \acs{ar} & $-1.10$ & [$-2.90$, $0.75$] & $W=65.0$ & .2356 & .3596 & $r_{rb}=-.316$ \\
Voice--No \acs{ar} & $0.93$ & [$-0.70$, $2.41$] & $W=68.5$ & .1798 & .3596 & $r_{rb}=.348$ \\
Voice--\acs{ar} & $2.03$ & [$0.38$, $3.70$] & $W=47.0$ & .0288 & .0864 & $r_{rb}=.552$ \\
\bottomrule
\end{tabular}%
}
\end{table}

\begin{table}[H]
\centering
\caption{Scale scoring and internal-consistency reliability by condition.}
\label{tab:scoring-reliability}
\small
\resizebox{\linewidth}{!}{%
\begin{tabular}{llrll}
\toprule
Measure & Condition & Items & Scoring rule & Reliability [95\% CI] \\
\midrule
\acs{sus} & \acs{ar} & 10 & \makecell[l]{Odd items: response $-1$;\\even items: $5-$response;\\sum multiplied by 2.5} & $\alpha=.854$ [$.549$, $.932$] \\
\acs{sus} & Voice & 10 & \makecell[l]{Odd items: response $-1$;\\even items: $5-$response;\\sum multiplied by 2.5} & $\alpha=.828$ [$.639$, $.910$] \\
\acs{tia} & No \acs{ar} & 19 & \makecell[l]{Averaging all 19 items\\and reversing Items 5, 7,\\10, 15, and 16} & $\alpha=.807$ [$.603$, $.881$]\\
\acs{tia} & \acs{ar} & 19 & \makecell[l]{Averaging all 19 items\\and reversing Items 5, 7,\\10, 15, and 16} & $\alpha=.779$ [$.617$, $.851$]\\
\acs{tia} & Voice & 19 & \makecell[l]{Averaging all 19 items\\and reversing Items 5, 7,\\10, 15, and 16} & $\alpha=.807$ [$.678$, $.875$]\\
\bottomrule
\end{tabular}%
}
\begin{minipage}{0.98\linewidth}\footnotesize
Higher \acs{sus} values indicate greater perceived usability; higher \acs{tia} values indicate greater trust in automation. Reliability is Cronbach's alpha with a 10,000-resample participant-bootstrap percentile CI.
\end{minipage}
\end{table}

\section{Study Materials}
\label{app:materials}
This appendix summarizes the questionnaires used in the study based on the exported EUSurvey forms\footnote{\url{https://ec.europa.eu/eusurvey}}. All forms started with a participant code field (``Insert the code that was given to you by the research team''). The items are reproduced to make the measurement choices and scoring auditable; participant codes and completed forms are not included.

\subsection{Pre-study demographics questionnaire}
\label{app:demographics}
Before the experimental tasks, participants completed a demographics questionnaire containing participant code, age, gender identity, profession, and whether they normally wear prescription glasses. This section also included the \ac{ati} scale~\cite{ati}. Each statement was rated on a six-point agreement scale from \emph{Completely Disagree} to \emph{Completely Agree}.

Additionally, participants reported prior experience with \ac{vr}/\ac{ar} using a five-point familiarity scale from \emph{No familiarity} to \emph{Expertly familiar} and a five-category item: 
\begin{itemize}
    \item I have never used \ac{vr} or \ac{ar}.
    \item I have tried \ac{vr} or \ac{ar} once or twice.
    \item I occasionally use \ac{vr} or \ac{ar} (e.g., a few times a year).
    \item I regularly use \ac{vr} or \ac{ar} (e.g., monthly).
    \item I frequently use \ac{vr} or \ac{ar} (e.g., weekly or more often).
\end{itemize}
Finally, participants answered a yes/no question asking whether they had taken part in a previous user study.

\subsection{Post-condition questionnaires}
\label{app:postcondition}
After each condition, participants completed a questionnaire. The No \ac{ar}, \ac{ar}, and Voice forms all included raw NASA-TLX, perceived safety, and the \ac{tia} items. 
Only the \ac{ar} and Voice forms included the System Usability Scale, because the No \ac{ar} condition had no interactive headset interface to rate.

\subsubsection{No \acs{ar} Control Questionnaire}
\label{app:noar}
\paragraph{Raw NASA-TLX} Workload was assessed using six raw NASA-TLX dimensions \cite{nasatlx}, each implemented as a 21-position slider. We scored position 1 as most successful (0 workload points) and position 21 as least successful (100 points).

\paragraph{\acl{tia}}
The form then presented 19 statements from K\"{o}rber's \acl{tia} questionnaire~\cite{korber2018trust}. Each was answered on a five-point agreement scale from \emph{Strongly disagree} to \emph{Strongly agree}, with an additional \emph{No response} option.

\paragraph{Perceived safety.}
Perceived safety was assessed with a 0--100 slider item, ``How safe did you feel during this task?'', with endpoints \emph{Not safe at all} and \emph{Completely safe}. The item only captures self-perceived safety. Continuous and in-situ measures offer an alternative way to capture moment-to-moment willingness to cross~\cite{slider}; our study followed a similar approach using one retrospective post-condition rating.

\subsubsection{\acs{ar} and Voice questionnaires}
\label{app:ar-stop}

The \ac{ar} and Voice forms began with the participant code and then included the following measures.

\paragraph{\acl{sus}}
Participants answered the following 10 items on a 5-point agreement scale from \emph{Strongly Disagree} to \emph{Strongly Agree}.

\paragraph{Remaining measures.}
Workload used the same six Raw NASA-TLX items listed in \autoref{app:noar}. The \ac{ar} and Voice forms used the same 19 items for \ac{tia} and the self-perceived safety slider.

\subsection{Post-study interview}
\label{app:interview}
The post-study form began with the participant code and included the following open-ended questions:
\begin{enumerate}
    \item How much control did you feel you had over the AV when you could interact using voice?
    \item How does the capability of having some degree of control over the AV influence your view on AVs?
    \item Wake-up words help voice systems to activate (e.g., ``Ok Google'' and ``Hey Siri''). What is your view on wake-up words in this situation? What wake-up words would you envision to be useful?
    \item Did you cross before the AV stopped? If so, why?
\end{enumerate}

The form concluded with a five-point slider asking, ``Was the headset disturbing to wear for this experiment?'' from \emph{Strongly Disagree} to \emph{Strongly Agree}.

\bibliographystyle{IEEEtran}
\bibliography{sample-base}

\end{document}